%% file: main.tex
\documentclass[twocolumn]{aastex701}

\newcommand{\Sec}[1]{Section~\ref{#1}}

\newcommand{\Eq}[1]{Equation~\ref{#1}}
\newcommand{\Fig}[1]{Figure~\ref{#1}}

\usepackage{graphicx}	
\usepackage{float}
\usepackage{subcaption}
\usepackage{wrapfig}
\usepackage[autostyle]{csquotes}
\usepackage{amsmath}	
\usepackage{tikz}
\bibpunct[, ]{(}{)}{,}{a}{,}{,}
\usetikzlibrary{arrows.meta,shapes, positioning, decorations.pathmorphing, arrows.meta, calc, shadings, positioning, fadings, shadows}

\begin{document}

\title{SAGE26 Paper II: Modelling JWST observations with highly-efficient star-forming galaxies}

\author[orcid=0009-0005-8465-2472]{Michael Bradley}
\affiliation{Centre for Astrophysics and Supercomputing, Swinburne University of Technology, PO Box 218, Hawthorn VIC 3122, Australia}
\affiliation{ARC Centre of Excellence for Dark Matter Particle Physics (CDM)}
\email[show]{mbradley@swin.edu.au}

\author[orcid=0000-0002-5009-512X]{Darren J. Croton}
\affiliation{Centre for Astrophysics and Supercomputing, Swinburne University of Technology, PO Box 218, Hawthorn VIC 3122, Australia}
\affiliation{ARC Centre of Excellence for Dark Matter Particle Physics (CDM)}
\affiliation{ARC Centre of Excellence for All Sky Astrophysics in 3 Dimensions (ASTRO 3D)}
\email[show]{dcroton@swin.edu.au}

\author[orcid=0000-0003-0250-3827]{Dhruba Dutta Chowdhury}
\affiliation{Centre for Astrophysics and Supercomputing, Swinburne University of Technology, PO Box 218, Hawthorn VIC 3122, Australia}
\affiliation{ARC Centre of Excellence for Dark Matter Particle Physics (CDM)}
\email{dhruba.duttachowdhury@yale.edu}

\author[orcid=0000-0002-5425-0641]{Robert Adriel Mostoghiu Paun}
\affiliation{Centre for Astrophysics and Supercomputing, Swinburne University of Technology, PO Box 218, Hawthorn VIC 3122, Australia}
\affiliation{ARC Centre of Excellence for Dark Matter Particle Physics (CDM)}
\affiliation{ARC Centre of Excellence for All Sky Astrophysics in 3 Dimensions (ASTRO 3D)}
\email{rmostoghiu@swin.edu.au}

\begin{abstract}
Recent James Webb Space Telescope observations reveal an abundance of massive galaxies at $z>6$, in tension with standard galaxy-formation models. We explore two proposed solutions that both produce highly efficient star-forming galaxies at early epochs of the Universe: the timescale-driven, feedback-free burst scenario and the dark matter acceleration-driven scenario. Implementing either in the SAGE26 semi-analytic galaxy formation model, otherwise unchanged, significantly increases the number of high-redshift massive galaxies and brings SAGE26 into agreement with JWST stellar mass functions at $z=6-11$ and cosmic star formation rate densities at $z=8-12$. Both raise the integrated star formation efficiency several-fold in the same haloes; without such a mode, SAGE26 underpredicts the stellar mass function at $z\approx10$ by an order of magnitude. We add a log-normal scatter in halo concentration to the acceleration-driven scenario, which smooths its sharp threshold into a transition with a physical origin. For the concentration scatter of relaxed haloes, this transition spans $0.47$ dex in halo mass, close to the $0.50$ dex of the ad hoc sigmoid used for feedback-free bursts. Although motivated by different physics, the two scenarios share a near-identical threshold and, with a common star formation law, yield population statistics that agree to within $\sim0.05$ dex at $z\geq5$.
\end{abstract}



\input{introduction}
\input{methods}
\input{results}
\input{discussion}
\input{conclusion}

\begin{acknowledgments}
DJC is a recipient of an Australian Research Council Future Fellowship (project No. FT220100841) funded by the Australian Government.\\
\\
DJC, RAMP and MB acknowledge this research was supported by the Australian Government through the Australian Research Council Centre of Excellence for Dark Matter Particle Physics (CDM, CE200100008).\\
\\
This work used the SCIPY \citep{virtanen2020}, NUMPY \citep{harris2020}, MATPLOTLIB \citep{hunter2007}, PANDAS \citep{mckinney2010}, ASTROPY \citep{theastropycollaboration2022}, and COLOSSUS \citep{diemer2018} packages for PYTHON.\\
\\
We used the OzSTAR supercomputer at Swinburne University of Technology for many aspects of this work, including running SAGE26. The OzSTAR supercomputing environment is managed through the Centre for Astrophysics \& Supercomputing with support from Swinburne IT. The supercomputing program receives continued financial support for operations from Astronomy Australia Limited and the Australian Commonwealth Government through the National Collaborative Research Infrastructure Strategy (NCRIS). The hardware for Ngarrgu Tindebeek was purchased through a grant from the Victorian Higher Education State Investment Fund (VHESIF).
\end{acknowledgments}
\section*{Data Availability}
SAGE26 (we use v1.0.0) is publicly available at \url{https://github.com/sage-home/SAGE26}, SAGEswarm is available at \url{https://github.com/sage-home/SAGEswarm}, and the interactive data visualisation tool ViSAGE is available at \url{https://github.com/sage-home/ViSAGE}.\\
\\
The Millennium Simulation was carried out by the Virgo Supercomputing Consortium at the Computing Centre of the Max Planck Society in Garching. It is publicly available at \url{https://www.mpa-garching.mpg.de/Millennium/}. The Uchuu Simulation was carried out by the Uchuu Collaboration and is publicly available at \url{https://www.skiesanduniverses.org/Simulations/Uchuu/}.

\bibliography{SAGE_bib}{}
\bibliographystyle{aasjournalv7}




\end{document}

%% file: introduction.tex
\section{Introduction}

The James Webb Space Telescope (JWST) has extended infrared observations to great distances, illuminating the galaxy population in the early Universe. Major extragalactic surveys including JADES \citep{eisenstein2026}, CEERS \citep{finkelstein2023}, COSMOS-Web \citep{casey2023,casey2024,shuntov2025,shuntov2025a}, EPOCHS \citep{conselice2025,harvey2025,westcott2025} and UNCOVER \citep{bezanson2024} have together imaged thousands of square arc-minutes to depths previously unseen.\\
\\
Early JWST observations confirmed an abundance of luminous galaxies at photometric redshift $z>10$ \citep{castellano2022,naidu2022,finkelstein2022a,harikane2023}. Subsequent surveys have confirmed many of these, including: GN-z11 at $z=10.60$ \citep{tacchella2023}, GHZ2/GLASS-z12 at $z=12.34$ \citep{castellano2024}, JADES-GS-z14-0 at $z=14.32$ and JADES-GS-z14-1 at $z=13.90$ \citep{carniani2024a}, and most recently MOM-z14 at $z=14.44$ \citep{naidu2026}. Together, these discoveries demonstrate that massive galaxies were already in place less than 300 Myr after the Big Bang, with masses and number densities exceeding standard predictions.\\
\\
Several proposed solutions attempt to explain this galaxy excess. For example, a top-heavy initial mass function may produce a sufficiently large fraction of massive stars, resulting in high ultraviolet luminosities \citep{harikane2023,harikane2024}. This raises the luminosities without requiring excessively large stellar masses. Another possibility is that Active Galactic Nuclei could be actively accreting and will emit higher amounts of UV radiation; these would be analogous to little red dots, inflating the inferred stellar masses of such galaxies \citep{matthee2024}.\\
\\
Some solutions have invoked changes to the standard cosmology. Early dark energy introduces an additional energy component in the very early Universe that decays shortly after matter-radiation equality occurs. This extra energy could accelerate the expansion of the Universe early on, resulting in significantly accelerated growth of dark matter haloes and a higher abundance of massive galaxies \citep{menci2022}.\\
\\
Another solution is raising the star formation efficiency directly. \cite{somerville2025} let star formation scale with gas surface density, calibrated on cloud-scale simulations to recover the observed ultraviolet number densities. \cite{lagos2026} model starbursts that are driven by violent disk instabilities within the SHARK model that broaden the ultraviolet luminosity functions at fixed halo mass.\\
\\
Semi-analytic models (SAMs) offer a powerful and computationally efficient approach to gaining insight into galaxy formation and evolution. They work by coupling dark matter halo merger trees from N-body cosmological simulations, such as the Millennium \citep{springel2005a} and Uchuu \citep{ishiyama2021}, with analytical prescriptions or recipes for baryonic processes such as gas cooling, star formation and feedback \citep{somerville2015,croton2016,lagos2018,lagos2024,delucia2024,fontanot2025,stevens2024}.\\
\\
SAMs can rapidly track galaxy evolution across cosmic time. This computational efficiency allows for the extensive exploration of physical parameter spaces and the generation of large mock surveys, making them ideal tools for investigating the massive, early galaxy populations revealed by the James Webb Space Telescope (JWST) \citep{donnan2022,labbe2023,finkelstein2022a,harikane2023}.\\
\\
The Semi-Analytic Galaxy Evolution (SAGE) model has historically been most successful at predicting galaxy statistics and properties in the local Universe (SAGE16, \citealt{croton2006,croton2016}). The recent SAGE26 update \citep{bradley2026} adds an updated star formation and stellar feedback recipe and the circumgalactic medium. It also incorporates feedback-free burst (FFB) galaxies, following the \cite{dekel2023} theoretical framework (referred to as D23) and the \cite{li2024} implementation (referred to as L24). Their rapid mass build-up provides a viable mechanism for the high-redshift massive galaxies observed by JWST. FFBs have also been implemented in the GAEA semi-analytic model \citep{cantarella2025}, where they can explain both the galaxy stellar mass and ultraviolet luminosity functions at $z\geq10$. Alternative ideas with similar behaviour have since emerged: the \cite{boylan-kolchin2025} (referred to as MBK25) framework uses the gravitational acceleration of the host dark matter halo as the criterion for highly efficient star formation at high redshift. In this paper we implement both criteria in SAGE26, in an otherwise unchanged base model, and compare their predictions for the high-redshift galaxy population.\\
\\
This paper is organised as follows: the next section summarises SAGE26. In \Sec{FFB_methods} we describe the FFBs and the MBK25 implementations, and compare the two. In \Sec{ffbs} we explore how both affect the galaxy population's integrated and non-integrated properties, such as the stellar mass function and the evolution of the cosmic star formation density. We end with a discussion and conclusions in \Sec{discussion} and \Sec{conclusion}, respectively.

\section{SAGE26 Overview}
SAGE26 is a comprehensive update to the Semi-Analytic Galaxy Evolution (SAGE) model \citep{croton2016}, with the full description presented in \cite{bradley2026} (referred to as B26). We summarise the key updates here.\\
\\
SAGE26 integrates four main observationally motivated physics improvements that work together to regulate galaxy formation across cosmic time. First, it divides the cold gas reservoir into atomic and molecular hydrogen following \cite{blitz2006}, with stars forming directly from $\rm H_2$ rather than the total cold gas. This provides a more physically motivated basis for star formation in low-mass and metal-poor systems.\\
\\
Second, supernova feedback follows the prescription found in the FIRE \citep{hopkins2016,hopkins2018,hopkins2020,hopkins2022} simulations following \cite{muratov2015}, with a velocity- and redshift-dependent mass-loading factor that efficiently regulates low-mass galaxies while preserving the gas supply in massive systems.\\
\\
Third, the baryon cycle now distinguishes between two halo regimes separated by a shock-stability mass $\rm M_{shock}=6\times 10^{11}\ M_{\odot}$ \citep{dekel2006}. Below this threshold, infalling gas is deposited into the circumgalactic medium and flows into the galaxy from there \citep{carr2023}. Above the threshold, gas is shock-heated to the virial temperature and cools radiatively, with cold streams providing additional accretion channels at high redshifts.\\
\\
Finally, B26 introduced an FFB galaxy population at ultra-high redshifts; here we compare it with an alternative criterion (\Sec{sec:mbk25_method}). Together, these updates regulate the baryon cycle coherently across cosmic time, with each addition or update contributing at different mass scales and environments to better reproduce many observations.\\
\\
SAGE26 was calibrated against the $z=0$ stellar mass function, $\rm H_2$ mass function, black hole-to-bulge mass relation, and the cosmic star formation rate density history using the SAGEswarm particle swarm optimisation package described in B26. We adopt the B26 calibration unchanged for every model in this work; no parameters were recalibrated, including when the efficient mode is switched off or its criterion is changed. This is because the star formation efficiency, $\rm \alpha_{SF}$, and the supernova feedback mass loading factor, $\rm \epsilon_{disk}$, do not depend on redshift, and mass loading rises as $\rm (1+z)^{1.25}$, so any recalibration that raised star formation at $z\geq7$ would also raise it at $z=0$, where these parameters are constrained by the observations.\\
\\
For this work, we run SAGE26 on the merger trees of Millennium \citep{springel2005a}, a $\rm (500\ h^{-1}\ Mpc)^3$ box of $2160^3$ dark matter particles of mass $\rm 8.60\times10^{8}\ h^{-1}\ {\rm M}_{\odot}$, run with the WMAP1 cosmology ($\Omega_{\rm m}=0.25$, $\Omega_{\Lambda}=0.75$, $h=0.73$, $\sigma_8=0.9$; \citealt{spergel2003}). Haloes and subhaloes are identified with \textsc{subfind} \citep{springel2001} and linked into merger trees with \textsc{lhalo-tree} \citep{springel2005a}, across 64 snapshots from $z\approx127$ to $z=0$.

%% file: methods.tex
\section{Star formation at high redshifts}\label{FFB_methods}

Our core experiment is to implement two models of highly efficient star formation at high redshift, each arising from ineffective stellar feedback.

\subsection{Feedback-Free Burst Framework}\label{sec:FFBs}
Within the D23 and L24 framework, FFBs occur when star-forming gas clouds reach densities where their gravitational free-fall and cooling times become shorter than the timescale for massive stars to evolve and explode as supernovae, which would otherwise produce feedback that suppresses galaxy growth.\\
\\
Such conditions result in a window of $\sim3$ Myr between the starburst and the onset of effective stellar winds and supernova feedback. D23 show that above a density of $\rm 3\times10^3\ cm^{-3}$, the free-fall time is $\sim1$ Myr or shorter, so star formation can run nearly to completion within that window.\\
\\
Further, D23 suggest that at these densities other conditions required for FFBs are also likely to be met. Clouds of $\rm \sim10^{6-7}\ M_{\odot}$ and sizes about $\sim10$ pc have surface densities high enough that radiation pressure and photoionisation are also ineffective over the same $\sim1$ Myr. If the metallicity is not negligible, the gas cools to star-forming temperatures of $\sim10$ K faster than it collapses. Clouds more massive than $\rm \sim10^4\ M_{\odot}$ are shielded from the supernova-driven winds and UV radiation from clusters formed in earlier FFB generations.\\
\\
D23 derives a threshold halo mass and redshift for when the above conditions are likely to be true. This helps identify the systems expected to be undergoing feedback free growth:
\begin{equation}
    \rm \frac{M_{vir,\ FFB}}{10^{10.8}\ M_{\odot}}\sim \left(\frac{1+z}{10}\right)^{-6.2}.
\label{eq:ffb_threshold}
\end{equation}
Following L24, we model the shift in galaxy population between normal star formation and FFB modes using a smooth transition across the vicinity of the threshold line and take the fraction of FFB galaxies to be:
\begin{equation}
    f_{\rm FFB}(\rm M_{vir},z)=\rm \mathit{S}\left(\frac{log[M_{vir}/M_{vir,\ FFB}(z)]}{\Delta\ log\ M}\right),
    \label{eq:ffb}
\end{equation}
where the sigmoid function S approximates the smooth transition, and $\rm \Delta\ log\ M$ is set to 0.15 dex. $f_{\rm FFB}$ is the fraction of haloes of mass $\rm M_{vir}$ at redshift $z$ in the FFB regime. Each galaxy is assigned a single uniform random number $u$ when it forms, which it keeps for life; at every snapshot it is in the FFB regime if $u<f_{\rm FFB}(\rm M_{vir,z})$. Each galaxy therefore has its own threshold mass, and it enters or leaves the FFB mode only as its halo mass crosses that threshold (as opposed to switching at random between snapshots).

\subsection{Dark Matter-Enhanced Star Formation}\label{sec:mbk25_method}
MBK25 presents an alternative physical motivation for high star formation efficiencies in massive, high-redshift haloes.\\
\\
Observational and theoretical results \citep{fall2010,colin2013,geen2017,kim2018,kruijssen2019,grudic2020,polak2024} point to a critical gravitational acceleration that can set the scale for which haloes achieve higher star formation efficiencies, $\rm g_{crit}\approx\langle \dot{p}/m_*\rangle\approx4.3\times10^{-10}\ m\ s^{-2}$ (equivalent to a critical surface density of $\rm \Sigma_{crit}=g_{crit}/\pi G\approx987\ M_{\odot}\ pc^{-2}$ or $\rm g_{crit}/G=3100\ M_{\odot}\ pc^{-2}$). This scale is set by the momentum flux per unit stellar mass supplied by a young population, summed over radiation pressure, stellar winds and supernovae. If the gravitational acceleration due to dark matter, g, exceeds it, feedback cannot efficiently unbind the gas, and the integrated star formation efficiency can be high.\\
\\
Therefore, the critical acceleration, $\rm g_{crit}$, acts as a threshold separating normal galaxy evolution, in which supernovae and stellar feedback efficiently regulate star formation ($\rm g\ll g_{crit}$), from an extreme regime in which gravity overcomes feedback ($\rm g\gg g_{crit}$), allowing highly efficient gas conversion, and therefore efficient star formation.\\
\\
To implement this acceleration-based star formation mode, we measure the gravitational acceleration at the centre of each dark matter halo, where we assume a Navarro, Frenk \& White (NFW) \citep{navarro1997} mass profile:
\begin{equation}
    \rm g_{max}=\frac{g_{vir}}{\mu(c)}\ \frac{c^2}{2},
\end{equation}
where c is the halo concentration, defined as the ratio of the virial radius to the NFW scale radius, $\rm c\equiv R_{vir}/r_s$. $\rm \mu(c)=ln(1+c)-c/(1+c)$ and $\rm g_{vir}$ is the acceleration at the virial radius:
\begin{equation}
    \rm g_{vir}=\frac{G\ M_{vir}}{R_{vir}^2}.
\end{equation}
At $z=10$, a $\rm 10^{11}\ M_{\odot}$ halo of median concentration ($\rm c=3.5$) reaches $\rm g_{max}/G\approx4700\ M_{\odot}\ pc^{-2}\approx1.5\ g_{crit}/G$, and a $\rm 10^{10.5}\ M_{\odot}$ halo ($\rm c=3.2$) $\rm \approx 0.9\ g_{crit}/G$. At $z=0$, by contrast, a Milky Way-mass halo ($\rm 10^{12}\ M_{\odot}$, median $\rm c=8.7$) reaches $\rm g_{max}/G\approx680\ M_{\odot}\ pc^{-2}$, and a $\rm 10^{15}\ M_{\odot}$ cluster (median $\rm c=3.8$) $\rm \approx2300\ M_{\odot}\ pc^{-2}$, both below $\rm g_{crit}$.\\
\\
The Millennium merger trees carry no fitted scale radius, and measuring the concentration inferred from $\rm V_{max}/V_{vir}$ is noisy near the resolution limit. Following  MBK25, we adopt the median concentration-mass-redshift relation, using the \cite{ishiyama2021} recalibration of the \cite{diemer2019} model for the 200c mass definition.\\
\\
In addition, at fixed halo mass, the population spans a log-normal distribution of concentrations with width $\rm \sigma_{ln\ c}\approx 0.2$ for relaxed haloes \citep{jing2000}. Each halo is assigned a random number at birth by drawing from the standard normal distribution, which determines its position relative to the median concentration-mass relation and remains fixed. At each snapshot, the halo’s concentration is then calculated using the median concentration at its current mass and redshift, together with its fixed random deviation from the median.\\
\\
\begin{figure*}
    \centering
    \includegraphics[width=\linewidth]{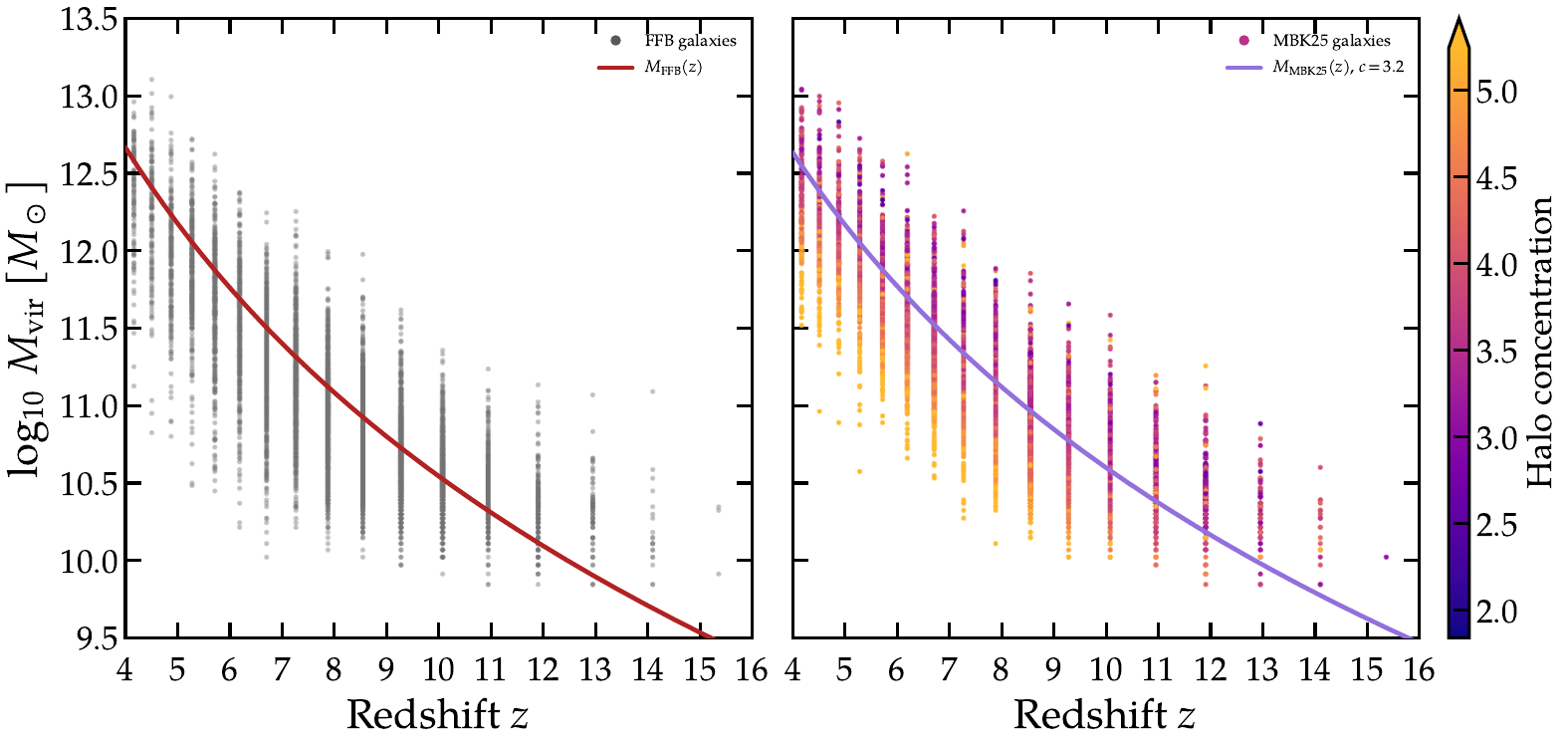}
    \caption{Comparison of the two selection criteria for dark matter haloes as a function of redshift. \textit{Left} is the FFB model's threshold mass $\rm M_{vir,FFB}(z)$ with the grey points being the selected FFB galaxies. \textit{Right}: galaxies selected by MBK25, coloured by their concentration, and the threshold $\rm g_{max}(M_{vir},z,c)=g_{crit}$ at the median concentration, $\rm c\approx3.2$ (purple line). Galaxies below the line sit in haloes more concentrated than the median.}
    \label{fig:FFB_selection}
\end{figure*}\\
More concentrated haloes reach higher central accelerations, so a halo is selected when its concentration is high enough to reach $\rm g_{crit}$ at its mass and redshift. When a halo's acceleration reaches or exceeds $\rm g_{crit}$, feedback can no longer regulate the rapidly assembling gas as it does at lower redshift, triggering a situation similar to the FFB mode. At fixed halo mass, the virial radius scales as $\rm (1+z)^{-1}$, so $\rm g_{vir}\propto M_{vir}^{1/3}(1+z)^2$, and a fixed virial acceleration corresponds to $\rm M_{vir}\propto (1+z)^{-6}$ (MBK25, eqs. $5-8$). Because the median concentration at fixed mass evolves, the virial acceleration at which $\rm g_{max}$ reaches $\rm g_{crit}$ drifts slightly with redshift, so the threshold mass at median concentrations departs from $\rm (1+z)^{-6}$; a power-law fit to it over $\rm 6<z<12$ gives $\rm (1+z)^{-6.06}$.\\
\\
MBK25 treats $\rm g_{crit}$ as a characteristic value separating inefficient from efficient star formation rather than a sharp threshold. Efficient star formation is confined to the central region inside $\rm r_{crit}$, where the acceleration exceeds $\rm g_{crit}$; assuming that baryons trace the total matter there, MBK25 predicts an integrated efficiency $\rm \epsilon\approx 0.5$ for the baryons within $\rm r_{crit}$. We instead use $\rm g_{max}\geq g_{crit}$ to select efficient haloes. Our MBK25 run is therefore a maximal version of the scenario; we return to this in \Sec{sec:future_limitations}.

\subsection{Model Comparison}\label{sec:both_models}

Regardless of the method, when a galaxy is in the highly efficient star formation mode, we modify the star formation rate to be:
\begin{equation}
    \dot{\rm m}_{*}=\rm \alpha_{eff}\ \frac{m_{ISM}}{t_{dyn,\ disk}},
\end{equation}
where the selected galaxies form stars from the interstellar medium ($\rm m_{ISM}$) with an increased star formation rate efficiency, with our baseline model adopting $\rm \alpha_{eff}=0.2$, instead of the default SAGE26 efficiency of $\rm \alpha_{SF}=0.05$ used in the normal regime. Supernova feedback operates as in the normal mode, at the same mass loading \footnote{Despite its name, feedback still occurs in the FFB and MBK25 regimes; it is just significantly less effective at regulating star formation. We return to this point in \Sec{sec:calibration}.}. $\rm t_{dyn,\ disk}$ is the dynamical time of the disk, which we express as $\rm t_{dyn,\ disk}=r_{disk}/V_{vir}$, with $\rm r_{disk}$ being the disk radius and $\rm V_{vir}$ the halo's virial velocity. The disk radius is determined by:
\begin{equation}
    \rm r_{disk}=\frac{3}{\sqrt{2}}\lambda R_{vir},
\end{equation}
which is three times the disk scale length proposed by \cite{mo1998}, based on the properties of the Milky Way \citep{vandenbergh2000}. We take the dark matter halo spin parameter, $\lambda$ \citep{bullock2001}, directly from the N-body simulation halo angular momentum vector.\\
\\
We run five models with this prescription, applying either the FFB or the MBK25 criterion with $\rm \alpha_{eff}=0.2$ or $1.0$ (the whole ISM converted in one disk dynamical time), and one model with neither (the no-FFB/MBK25 model). For per-halo comparisons, we select central galaxies in haloes resolved by at least 20 subhalo particles, and classify a galaxy as FFB or MBK25 at a given snapshot if its halo satisfies that model's criterion. We use the same random number for a given galaxy in both runs; the FFB run applies it to $f_{\rm FFB}$, and the MBK25 run uses it to set the halo's concentration from the log-normal distribution. In both, a low draw favours selection. Because all runs share the same merger trees, each FFB or MBK25 galaxy is compared with the galaxy hosted by the same halo in the no-FFB/MBK25 run, identified by matching halo position and virial mass.\\
\\
The MBK25 criterion ($\rm g_{max}>g_{crit}$) depends on halo concentration and mass, so it does not define a single mass threshold: a more concentrated halo crosses $\rm g_{crit}$ at lower mass. To be able to compare with the FFB mass threshold, we quote the mass at which a halo of median concentration sits exactly on this criterion. Solving $\rm c=\bar{c}(M,z)$ and $\rm g_{max}(M,z,c)=g_{crit}$ together gives $\rm c\approx3.2$ at all redshifts of interest ($3.19-3.27$ over $\rm 6<z<12$), i.e. $\rm c\approx 3.2$ is the \cite{ishiyama2021} median concentration of a halo lying exactly at the threshold.\\
\\
Illustrated in \Fig{fig:FFB_selection}, both frameworks select a similar population of galaxies in the mass-redshift plane, despite their different physical motivations. In the right panel we show the MBK25 galaxies, with the purple line, $\rm g_{max}=g_{crit}$, tracing the median concentration. MBK25 haloes are coloured by concentration: haloes below the line are selected only if their concentration is above the median, while those above it are massive enough to be selected at lower concentrations as well. The left panel shows the FFB galaxy equivalent and the threshold $\rm M_{vir,FFB}(z)$ of \Eq{eq:ffb_threshold}, which at $z\approx10.1$ is $\rm M_{vir}\approx10^{10.5}\ M_{\odot}$; here the spread in the selected haloes comes from the sigmoid of \Eq{eq:ffb}.\\
\\
The two panels smooth the same boundary in different ways. In the MBK25 panel, the smoothing has a physical motivation: at fixed mass, more concentrated haloes reach $\rm g_{crit}$ first, and a $\rm \sigma_{ln\ c}=0.2$ scatter in concentration spreads the threshold over 0.47 dex in halo mass. In the FFB panel, the sigmoid smoothing results in a comparable smoothing of 0.5 dex from \Eq{eq:ffb} but is ad hoc, and its link to any halo property is not established in L24.\\
\\
The two thresholds come from different limits on feedback. MBK25 asks whether gravity can hold gas against the momentum young stars inject into the system, while FFBs require that gas be converted to stars before that momentum arrives. We discuss this further in \Sec{sec:spread_in_conc}.

%% file: results.tex
\section{High-Redshift Galaxy Formation}\label{ffbs}

We now apply both criteria to the galaxy population, measuring their instantaneous and integrated statistics, and matching haloes across runs as described in \Sec{sec:both_models}.
\begin{figure*}
    \centering
    \includegraphics[width=0.8\linewidth]{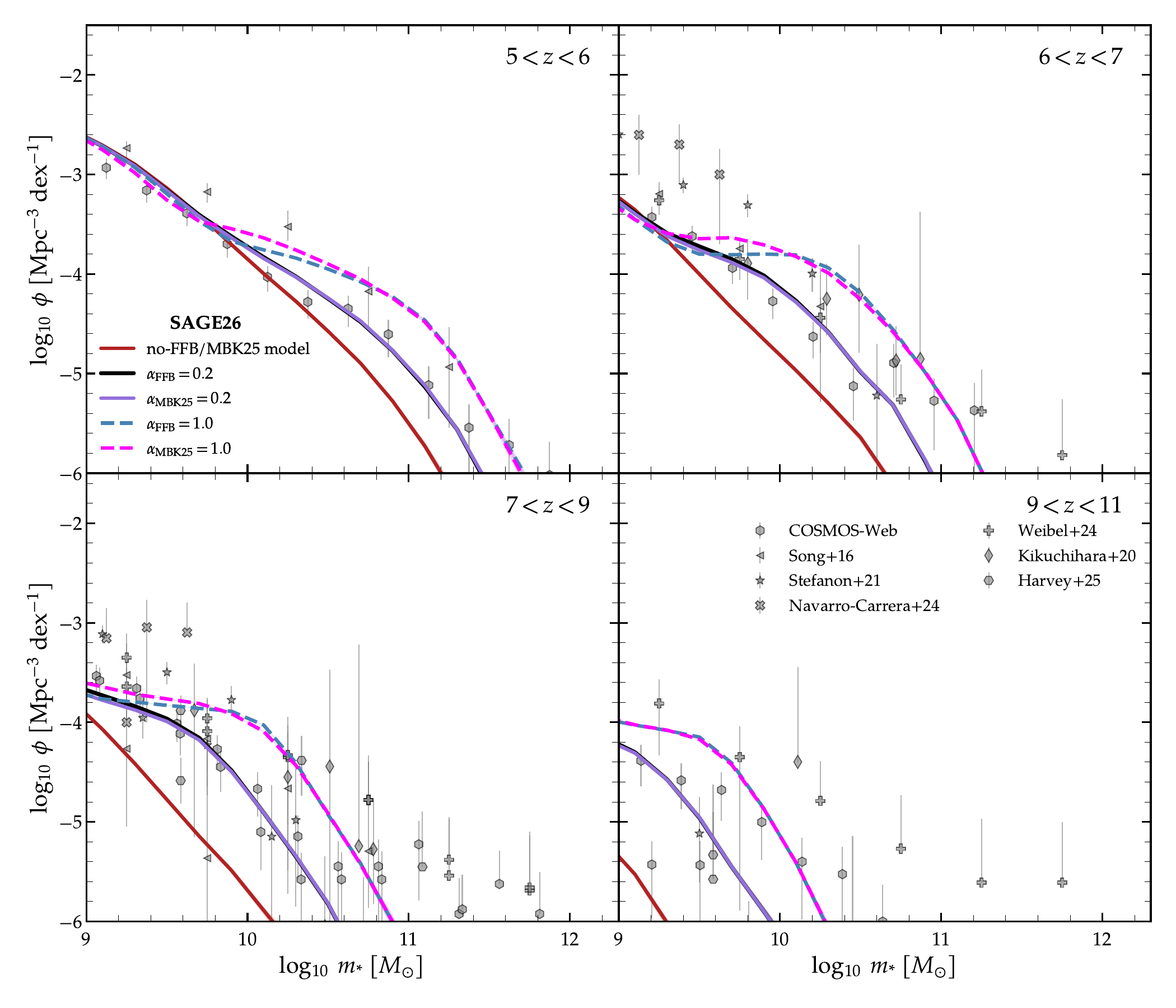}
    \caption{The stellar mass function from $z\sim5$ to $z\sim11$ comparing $\rm \alpha_{eff}=0.2$ (black line for FFB and purple line for MBK25 implementations), $\rm \alpha_{eff}=1.0$ (blue dashed line for FFB and magenta dashed line for MBK25) and no-FFB/MBK25 model (dark-red solid line). Model curves are a single snapshot in each bin ($z=5.3,\ 6.7,\ 7.9,\ 10.1$). Without efficient star-forming galaxies, SAGE26 underproduces massive galaxies at these higher redshifts, showing that a low, constant star formation efficiency cannot reproduce these abundances in our model. Observations (markers) are from \citet{song2016,kikuchihara2020,stefanon2021,navarro-carrera2024,weibel2024,harvey2025} and COSMOS-Web \citep{shuntov2025,shuntov2025a}.}
    \label{fig:SMF_FFBs}
\end{figure*}
\subsection{The High-Redshift Galaxy Population}\label{sec:smf_csfrd_smd}

In B26, Figure 12 showed that SAGE26 reproduces the galaxy stellar mass function across cosmic time, with the high-redshift agreement attributed to including FFB galaxies. Here we examine that high-redshift population in detail, comparing the FFB and the MBK25 models.\\
\\
In \Fig{fig:SMF_FFBs} we show the critical impact of including these highly star-forming regimes on SAGE26's ability to produce a massive galaxy population at redshifts $z\sim5-11$. The dark red solid lines show galaxies in the no-FFB/MBK25 run. The black and purple solid lines add FFB and MBK25 implementations with an efficiency of $\rm \alpha_{eff}=0.2$, while the blue and magenta dashed lines present the same but with $\rm \alpha_{eff}=1.0$; we discuss the values of $\rm \alpha_{eff}$ in \Sec{sec:calibration}.\\
\\
At $\rm 5<z<6$, the differences between models remain modest for lower-mass galaxies ($\rm 10^{9}\ M_{\odot}<m_*<10^{10}\ M_{\odot}$) but become evident for massive galaxies ($\rm m_*>10^{10}\ M_{\odot}$). At $z>6$, this divergence expands to lower masses, and increasingly so to higher redshifts. The FFB and MBK25 curves are indistinguishable at every redshift shown, while both lie up to $0.7-1.5$ dex above the no-FFB/MBK25 model.\\
\\
SAGE26 without either model progressively underproduces massive galaxies, falling well below observations by $\rm \sim0.5\ dex$ for high redshifts. By $z=10$, SAGE26 without the highly star-forming models falls below the figure's lower axis limit, indicating an almost complete absence of galaxies in this mass range. At $z>7$ the highest-mass bins lie above all models; these are the least secure measurements \citep{weibel2024}, affected by Eddington bias, which our curves do not include.\\
\\
The enhancement pattern in which high star-formation modes progressively dominate the massive galaxy population at early times is driven primarily by the declining halo mass threshold for the efficient mode.
\begin{figure}
    \centering
    \includegraphics[width=\linewidth]{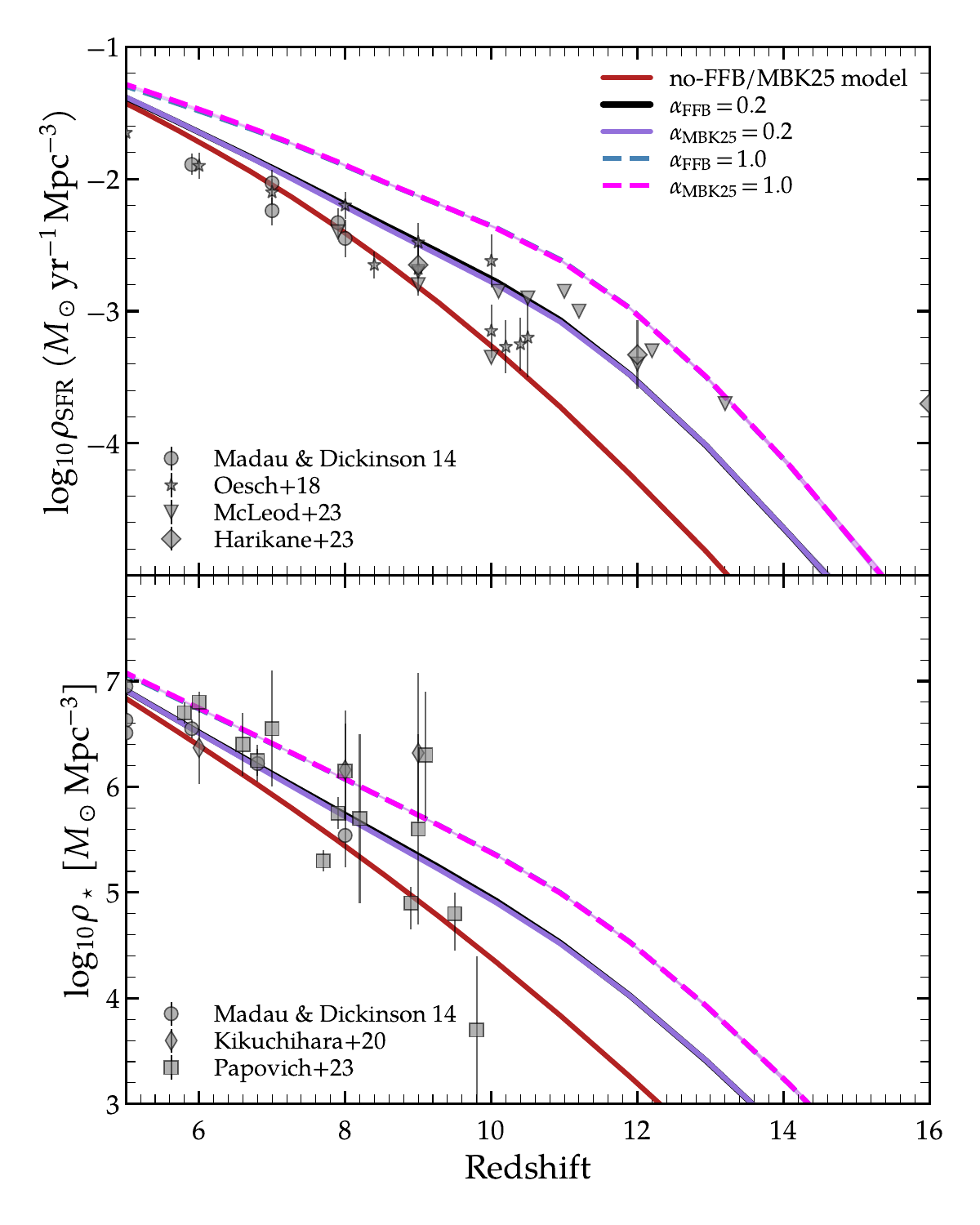}
    \caption{Cosmic star-formation rate density (top) and stellar mass density (bottom) as a function of redshift. SAGE26 is shown for highly efficient star-forming galaxies with $\rm \alpha_{eff}=0.2$ (black line for FFB and purple line for MBK25 implementations), and with $\rm \alpha_{eff}=1.0$ (blue dashed line for FFB and magenta dashed line for MBK25). We compare to SAGE26 without either FFB or MBK25 implementations (red line), and the following observations \citet{madau2014,oesch2018,kikuchihara2020} and \citet{mcleod2023,harikane2023,papovich2023}. \citet{madau2014} are shifted from Salpeter to Chabrier ($-0.24$ dex). Above $z\approx10.7$ the threshold falls below 20 particles, so model values there are lower limits.}
    \label{fig:densities_ffbs}
\end{figure}\\
\\
\Fig{fig:densities_ffbs} shows the full extent of the two criteria, from high to ultra-high redshift. The top panel shows the cosmic star-formation density history ($\rm \rho_{SFR}$), and the bottom panel shows the stellar mass density history ($\rm \rho_*$). Also shown are observations from \cite{madau2014,oesch2018,kikuchihara2020,mcleod2023,harikane2023} and \cite{papovich2023}; lines and colours are as per \Fig{fig:SMF_FFBs}.\\
\\
In the top panel, at $z\sim6$, both the FFB and MBK25 models provide a modest enhancement of $\rm \sim 0.1\ dex$ in $\rm \rho_{SFR}$, rising to $\rm \sim0.8\ dex$ at $z\sim12$. Without either mode, the results fall below the JWST measurements of \cite{mcleod2023}, and below \cite{harikane2023} at $z=12$. With either mode, it matches \cite{mcleod2023} on average over $z\approx8-12$. At $z\lesssim8$, the efficient models lie $0.1-0.3$ dex above \cite{madau2014}, and the model without either mode within $0.2$ dex.\\
\\
Raising the efficiency to $\rm \alpha_{eff}=1.0$ adds a further 0.2 dex at $z\approx6$ and 0.5 dex at $z\gtrsim10$. This closes the remaining gap at ultra-high redshifts, but at $z\lesssim10$ the $\rm \alpha_{eff}=1.0$ model lies $0.4-0.6$ dex above \cite{madau2014} and \cite{oesch2018}. The fiducial $\rm \alpha_{eff}=0.2$ is therefore consistent with the data below $z\approx10$, while the highest redshift measurements allow higher efficiencies.\\
\\
The stellar mass density in the bottom panel of \Fig{fig:densities_ffbs} follows the same pattern as the star-formation rate density. With $\rm \alpha_{eff}=0.2$, the model lies within about 0.15 dex of \cite{madau2014} and \cite{papovich2023} (median offsets of $+0.1$ and $-0.08$ dex, against $-0.27$ dex from \citealt{papovich2023} without either mode), but remains $0.4-0.9$ dex below \cite{kikuchihara2020} at $z=8-9$, which only $\rm \alpha_{eff}=1.0$ reaches.\\
\\
Two caveats apply at the highest redshifts. The model densities include only galaxies in resolved haloes, and above $z\approx10.7$ the threshold mass falls below 20 particles, so the model values there are lower limits. Several JWST measurements also come from UV luminosity densities with conversions close to the Salpeter scale, which would place them up to 0.2 dex above our Chabrier-based model before any physical difference.

\subsection{Properties and Star Formation Histories of Efficient Galaxies}\label{ffb_properties}

\begin{figure*}
    \centering
    \includegraphics[width=\linewidth]{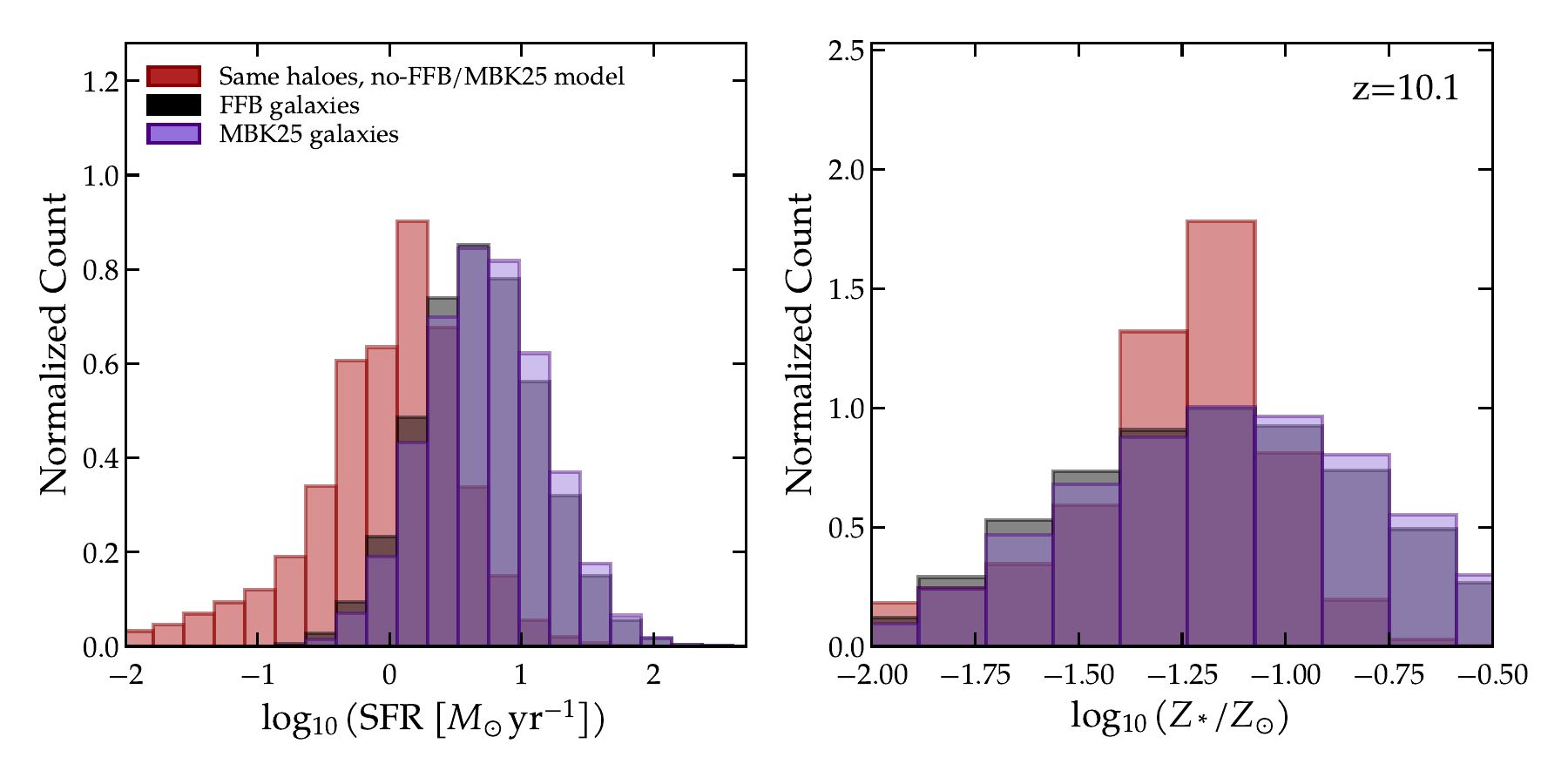}
    \caption{Comparison of galaxy properties for efficient star-forming galaxies (black bars for FFB implementation and purple for MBK25 star-forming galaxies) and the same haloes in the no-FFB/MBK25 run (red bars) at $z\sim10.1$. \textit{(left)} Star formation rate: FFB and MBK25 galaxies show higher star formation rates compared to no-FFB/MBK25 model galaxies, consistent with their higher instantaneous star formation efficiency. \textit{(right)} Stellar metallicity distribution: both populations have low metallicities, as expected for young systems at cosmic dawn, but overall FFB and MBK25 galaxies show higher metallicities than no-FFB/MBK25 model galaxies.}
    \label{fig:ffb_props}
\end{figure*}
\begin{figure*}
    \centering
    \includegraphics[width=\linewidth]{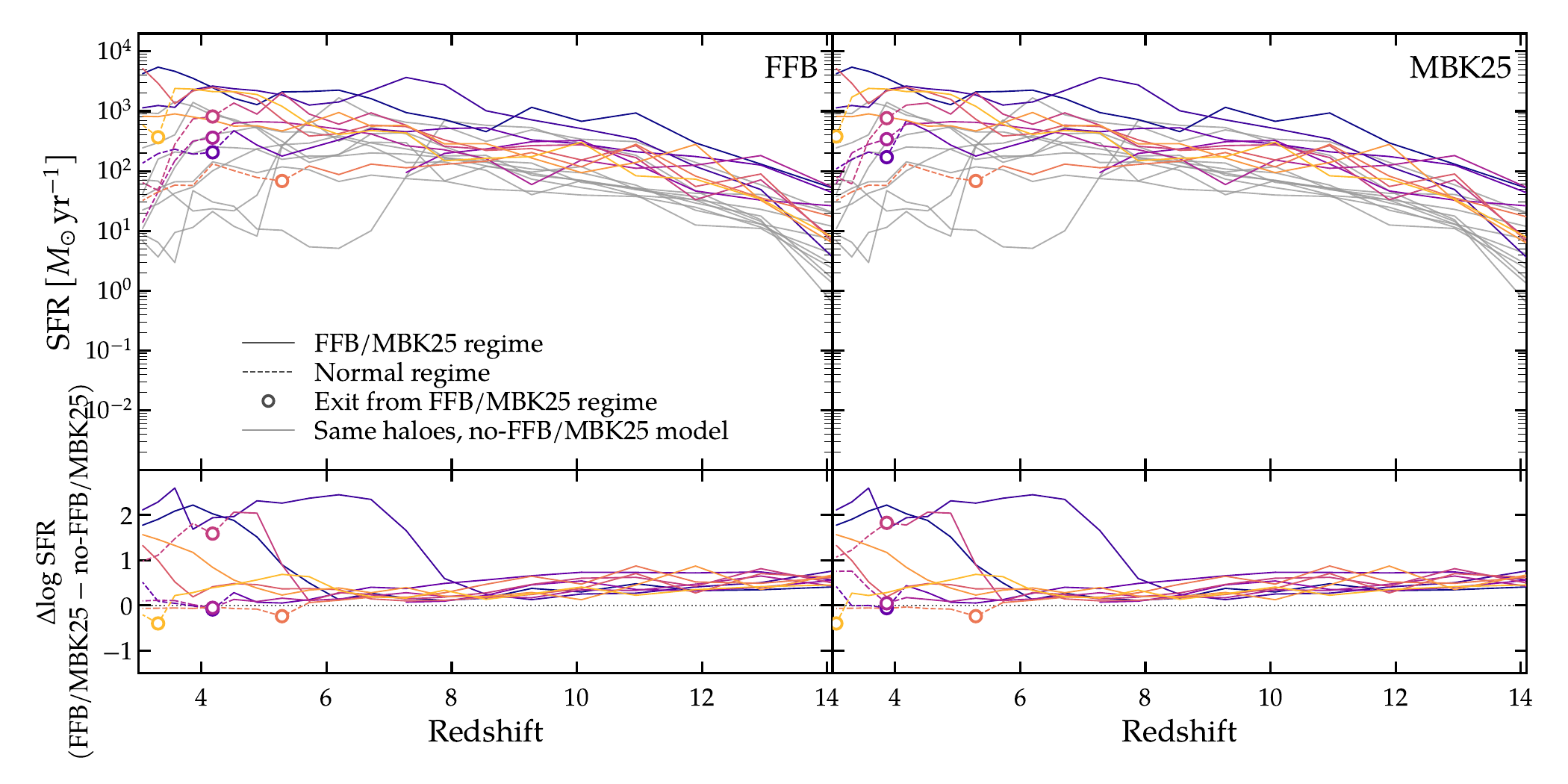}
    \caption{Star formation histories of the ten most massive centrals from $z\approx 14$ to $z=3$, in the FFB mode (left panels) and in the MBK25 mode (right panels). Each colour is one halo; solid and dashed segments mark the efficient and normal regimes, and open circles mark exits from the efficient regime. Thin grey lines show the same haloes in the no-FFB/MBK25 run, and the narrow panels show $\rm \Delta\log SFR$ relative to that run. In the efficient regime, the same haloes form stars $\approx0.3-0.5$ dex faster than without it.}
    \label{fig:bursts_vs_nonbursts_time}
\end{figure*}
To understand how the integrated star formation efficiency builds up in individual galaxies, we examine the instantaneous properties of the highly efficient galaxies and how their star formation histories produce the behaviour observed at the population level.\\
\\
In \Fig{fig:ffb_props}, we compare matched galaxies (black bars for the FFB implementation and purple bars for the MBK25 method) with the same haloes in the no-FFB/MBK25 run (red bars) at $z=10.1$. We chose this epoch to represent a theoretical \enquote{sweet-spot} in either model's activity, before the rapid decline of the selected galaxies at $z\leq6$.\\
\\
The left panel of \Fig{fig:ffb_props} shows the distribution of star formation rates (normalised to unit area) at $z\sim10.1$. The median $\rm log_{10}\ SFR$ for the no-FFB/MBK25 population sits at $\rm \sim0.05$ (approximately $\rm 1.1\ M_{\odot}\ yr^{-1}$), while the efficient population from the MBK25 model at $\rm log_{10}\ SFR$ of $\rm \sim0.73$ (approximately $\rm 5.3\ M_{\odot}\ yr^{-1}$) and for the equivalent FFB model, $\rm \sim0.68$ (approximately $\rm 4.8\ M_{\odot}\ yr^{-1}$). This factor of $4-5$ increase results directly from the efficient galaxy implementations. It reflects both the higher efficiency and the larger reservoir, since the efficient mode draws on all cold gas rather than $\rm H_2$ alone.\\
\\
The right panel of \Fig{fig:ffb_props} shows the stellar metallicity distribution (normalised to unit area). We find higher metallicities in the efficient populations relative to SAGE26 without any efficiency boost. The median stellar metallicity is $\rm 0.069\ Z_{\odot}$ for the FFB galaxies, and $\rm 0.075\ Z_{\odot}$ for the MBK25 galaxies, against $\rm 0.055\ Z_{\odot}$ for no-FFB/MBK25 model galaxies. Efficiently star-forming galaxies assemble stellar mass more efficiently, reaching higher cumulative chemical enrichment levels.\\
\\
To compare on an object-to-object basis, in \Fig{fig:bursts_vs_nonbursts_time} we follow the star formation histories of ten haloes from $z\approx14$ to $z=3$. We select the ten most massive resolved central galaxies at $z=10.1$ in the FFB regime. Each is followed along its own merger tree in that run, and the galaxy hosted by the same halo is then identified in the MBK25 and no-FFB/MBK25 runs. Every tracked halo is recovered in both comparison runs at every snapshot. The figure shows the same ten haloes in all three runs, and any differences are due solely to the star-formation enhancement (or not).\\
\\
The left panels show the FFB run and the right show the MBK25 run. In each model's SFR panel, coloured lines trace the ten galaxies, with one colour per halo in both models; solid segments mark the efficient regime (FFB/MBK25 mode) and dashed segments the normal star formation mode. Open circles mark each transition from the efficient to normal regime, and thin grey lines show the same haloes in the no-FFB/MBK25 run. Below each SFR panel, we plot the per-halo difference, $\rm \Delta log\ \mathrm{SFR}$, between that model and the no-FFB/MBK25 run.\\
\\
While in the efficient regime, the same haloes form stars faster than without it: the median boost is $\approx0.4$ dex (a factor of $\approx2.6$). It is largest at early times, $\approx0.5$ dex at $z\gtrsim12$ and $\approx0.3$ dex at $\rm 7\lesssim z\lesssim10$ (a factor of $\approx2$). The boost does not vanish at lower redshift: between $\rm 3<z<7$ the same haloes still form stars $\approx0.4$ dex (a factor of $\approx2.4$) faster than in the no-FFB/MBK25 run. We discuss the lower-redshift population in \Sec{sec:low_redshifts}.\\
\\
Each halo changes regime at most once. In both models, five of the ten haloes leave the efficient regime once and do not return, and the other five stay in it throughout. Near the boundary, whether a halo is selected depends on its own threshold (see \Sec{sec:FFBs} and \Sec{sec:mbk25_method}), so a halo switches regime when its mass crosses that threshold rather than at random.\\
\\
Both thresholds rise simply as redshift decreases, so a halo leaves the efficient regime when its growth falls behind the threshold. The few most massive haloes stay above the thresholds to $z\approx3$, because their mass grows as fast as the threshold rises. Interestingly, without the efficient mode, the same haloes grow black holes $0.6-1.2$ dex more massive (not shown), and their star formation falls by up to two orders of magnitude, which the efficient modes avoid. The efficient modes change how quickly a galaxy consumes its fuel for star formation, and thus the gas available for later star formation and black hole growth. The same halo therefore follows a different gas and star formation history in each run, and the difference persists after it leaves the efficient regime.

\subsection{The most massive galaxies at fixed number density}\label{galaxies_methods}
\begin{figure}
    \centering
    \includegraphics[width=\linewidth]{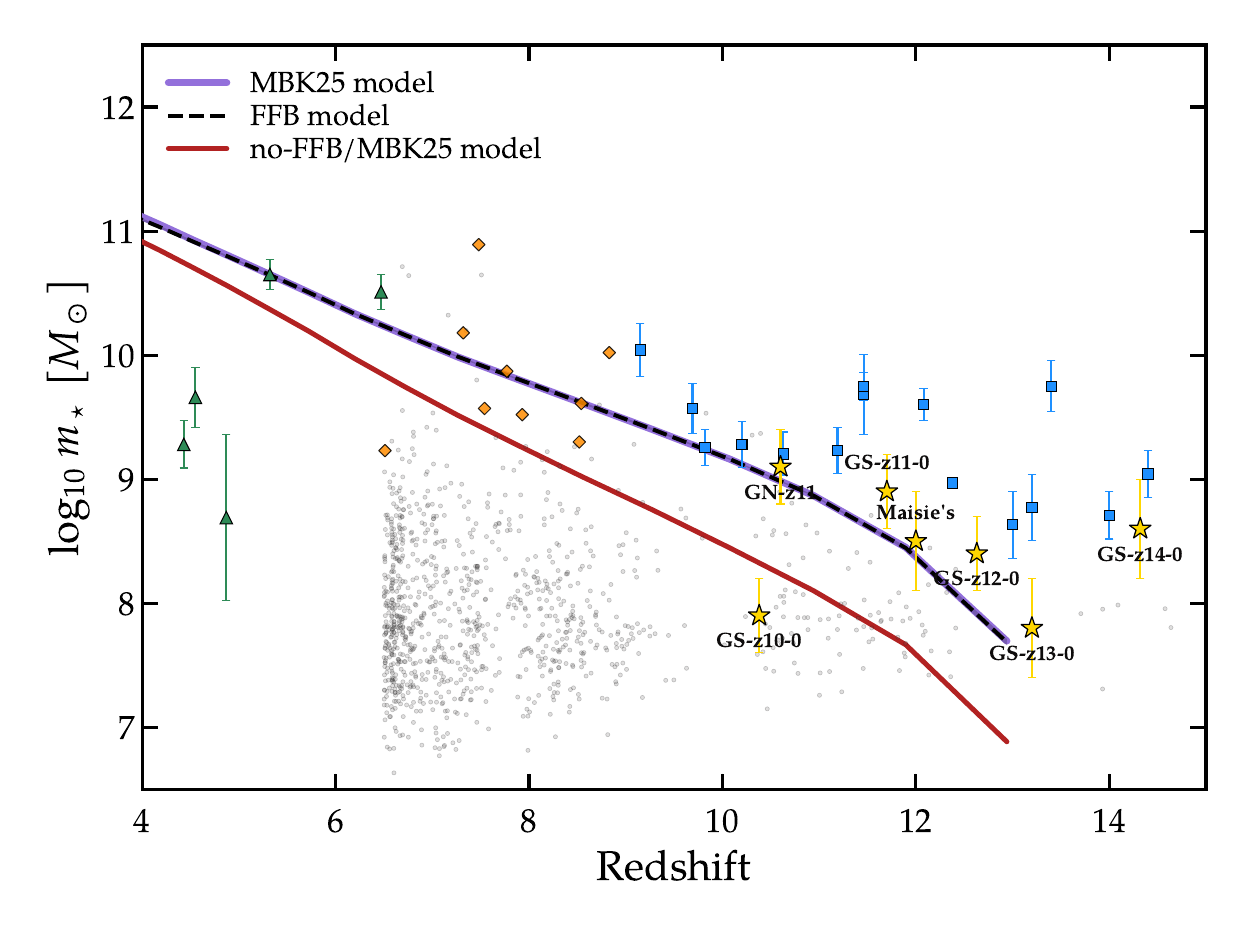}
    \caption{Stellar mass of galaxies at a fixed cumulative comoving number density of $\rm n=10^{-5}\ Mpc^{-3}$ as a function of redshift for the MBK25 implementation (purple) and the FFB model (black). Above $z\approx10.7$ the threshold mass falls below 20 simulation particles, so model values there are lower limits. We also compare with a model in which neither mode operates (red), and with observations from the EPOCHS survey (grey dots), JWST (gold diamonds), COSMOS-Web (blue squares), CEERS (green triangles), and the latest JWST discoveries (gold stars). The enhanced star formation efficiency results in more massive galaxies in SAGE26, creating galaxies that closely resemble recent observations.}
    \label{fig:ffb_dist}
\end{figure}

JWST surveys tend to find the most massive galaxies in their volume, so a median over a model population is not the right comparison. Instead, we compare at fixed cumulative comoving number density.\\
\\
At each snapshot, we rank every resolved galaxy (at least 20 particles) by stellar mass and take the stellar mass of the $\rm (nV)$-th most massive, where $\rm V$ is the simulated comoving volume. This is the stellar mass above which galaxies have a number density $\rm n$. Repeating this at every snapshot from $z=4$ to 15 gives the stellar mass of galaxies of that rarity as a function of redshift, shown in \Fig{fig:ffb_dist} for $\rm n=10^{-5}\ Mpc^{-3}$. This is roughly one galaxy per volume of the deep JWST fields; wider surveys such as COSMOS-Web probe rarer objects, so the comparison is indicative. The shaded bands are the $\rm 1\sigma$ scatter between the eight octants of the box.\\
\\
We also compare to the SAGE26 model without FFB and MBK25 galaxies (red) and observations from the EPOCHS survey \citep{harvey2025} (grey dots), JWST massive disk galaxies \citep{baggen2023} (gold diamonds), COSMOS-Web super-bright galaxies \citep{casey2024} (blue squares), and CEERS massive disk galaxies \citep{sunSun2024} (green triangles), the latest JWST discoveries including GN-z11 \citep{tacchella2023}, GS-Z10 to GS-Z13 \citep{robertson2023}, GS-Z14 \citep{carniani2024a} and Maisie's Galaxy or CEERS2-5429 \citep{finkelstein2022a}.\\
\\
Both methods track the observations well across $z=4-12$, while the no-FFB/MBK25 model falls short of the most recent JWST survey observations. Both criteria raise the stellar mass at this number density by $0.6-0.8$ dex over the no-FFB/MBK25 model at $\rm 8.5<z<13$. At $z\geq5$, no population statistic we examine separates the two criteria by more than $\sim0.05$ dex, well below current observational uncertainties.

%% file: discussion.tex
\section{discussion}\label{discussion}
\subsection{Integrated Star Formation Efficiency}\label{sec:calibration}

The fiducial $\rm \alpha_{eff}=0.2$, a free parameter chosen in B26 to match the $z\approx6-8$ stellar mass functions, reproduces the stellar mass function (\Fig{fig:SMF_FFBs}) and the cosmic star formation rate and stellar mass densities below $z\approx10$ (\Fig{fig:densities_ffbs}); higher values of $\rm \alpha_{eff}$ are allowed only by the highest-redshift measurements (\Sec{sec:smf_csfrd_smd}).\\
\\
To see how the efficient mode produces these abundances, we measure the integrated star formation efficiency $\rm \epsilon_{SFE} \equiv m_*/(\mathit{f}_b\ M_\mathrm{vir})$ for efficient star-forming galaxies and standard galaxies from  SAGE26, with and without the FFB or MBK25 implementations.\\
\\
At $z=10.1$, the FFB implementation converts a median $3.3\%$ of their available baryons to stars, and the MBK25 $3.6\%$, compared with $0.8\%$ for the same haloes in SAGE26 without either implementation. That is approximately four times more efficient: halo by halo, every FFB and MBK25 galaxy is more efficient than its standard counterpart, by a median factor of $\sim5.3$. About $10\%$ of FFB galaxies reach $\rm \epsilon_{SFE}>10\%$, while almost none ($0.1\%$) of the standard galaxies exceed $5\%$.\\
\\
\cite{fu2026a} find the same trend at higher efficiencies. They define the integrated efficiency as $\rm \epsilon_{SFE}$ and infer it from observed UV luminosity functions by abundance-matching star formation rates to halo accretion rates. They find $\rm \epsilon_{SFE}\approx0.7$ in the most massive haloes at $z=6-8$, rising to $\rm \epsilon_{SFE}\geq0.8$ at $z>9$ for galaxies greater than $\rm 5\times10^{10}\ M_{\odot}$. SAGE26 shows the same rise with halo mass and redshift but at lower values: medians reaching $\rm \epsilon_{SFE}=0.1$ at similar redshifts for the same halo mass. \cite{fu2026a} note that their values fall by a factor of $2-3$ for a top-heavy IMF, and are $2-3$ times lower when inferred from the stellar mass function rather than the UV luminosity function at $z\geq8$. Part of the difference therefore comes from the conversion from UV light to star formation rate, which SAGE26 does not model, and part comes from supernova feedback, which SAGE26 retains in the efficient mode as a model choice.\\
\\
Retaining this feedback is consistent with both frameworks: neither switches feedback off, and both change how it regulates star formation. In the FFB picture, feedback-free applies to individual clouds. A dense cloud forms its stars in $\sim1$ Myr, before its own winds and supernovae switch on \citep{dekel2023}, but an FFB galaxy builds up over many generations of such clouds, and supernovae from earlier generations drive a steady galactic wind \citep{li2024}. In the MBK25 picture, young stars still inject momentum, but where the acceleration exceeds $\rm g_{crit}$, it is too weak to overcome dark-matter gravity \citep{boylan-kolchin2025}. SAGE26 resolves neither individual clouds nor the region inside $\rm r_{crit}$, so in the efficient mode we raise the star formation efficiency and keep supernova feedback at its normal strength, standing in for the galactic wind in the first picture and the momentum injection in the second and part is the supernova feedback that SAGE26 retains in the efficient mode: in a test run with this feedback switched off, the median $\rm \epsilon_{SFE}$ at $z\approx10$ rises by $\approx0.6$ dex, to $\approx0.2$.

\subsection{Transition smoothing: sigmoid width versus concentration scatter}\label{sec:spread_in_conc}

MBK25 already noted that the two thresholds are closely related; we show the similarities in \Sec{sec:both_models}. At fixed virial acceleration, the virial mass scales as $\rm (1+z)^{-6}$ (MBK25, eq. 8), and the D23 FFB threshold mass of $\rm 10^{10.5}\ M_{\odot}$ at $z\approx10.1$ corresponds to a constant $\rm g_{vir}/G=390\ M_{\odot}\ pc^{-2}$. Its evolution with redshift closely matches that of the MBK25 threshold. D23 also include a surface-density criterion: radiative feedback cannot eject the gas from a cloud above $\rm \Sigma_{crit}\sim\langle\dot{p}/m_*\rangle$ (D23, eq. 9), the same $\rm \langle\dot{p}/m_*\rangle$ argument that MBK25 use for $\rm g_{crit}$. Applied to disk clumps, it gives a threshold surprisingly close to their density-based one (D23, eqs. 62 and 67). MBK25 cautions, however, that the exact agreement in normalisation is coincidental, since D23 did not, and could not, fix the threshold mass to per cent accuracy. Regardless, the two thresholds nearly coincide; the remaining question is the width of the transition around them.\\
\\
L24 do not switch haloes into the FFB regime at a single mass. Instead, the probability that a halo is an FFB galaxy rises smoothly across the threshold. L24 describe both the sigmoid form and its 0.15 dex width as arbitrary choices that do not qualitatively affect their results.\\
\\
The MBK25 criterion provides a physical origin for such a transition. A halo's peak acceleration depends on its concentration as well as its mass and redshift, and haloes of the same mass span a range of concentrations. Near the threshold mass, more concentrated haloes reach the critical acceleration, while less concentrated ones do not, so the selected fraction rises smoothly with mass; this matters only near the threshold. With $\rm \sigma_{\ln c}=0.2$, the selected fraction rises from 16\% to 84\% over 0.47 dex in halo mass compared with 0.50 dex from the L24 sigmoid. The arbitrary width chosen by L24 is therefore the width that a modest concentration scatter produces, typical of relaxed haloes.\\
\\
Measured from our selection function, the width scales as $\rm \approx2.35\ \sigma_{ln\ c}$ dex: a scatter of $\rm \sigma_{ln\ c}=0.1,\ 0.3\ or\ 0.41$ gives transitions of 0.23, 0.70 or 0.96 dex. MBK25 shows a concentration of $\rm c=2-5.5$ at $z=10$, which roughly spans the central 68\% range in \cite{yung2024} simulations. This implies $\rm \sigma_{ln\ c}\approx0.5$ and a transition width of more than 1 dex. However, MBK25 adopt the mean concentration-mass relation and leave a distribution of concentrations at fixed mass and redshift as future work. The true width of the transition, and whether concentration is its main source, therefore remain open questions, and we regard both $\rm \Delta log\ M$ and $\rm \sigma_{\ln c}$ as free parameters.
\begin{figure}
    \centering
    \includegraphics[width=\linewidth]{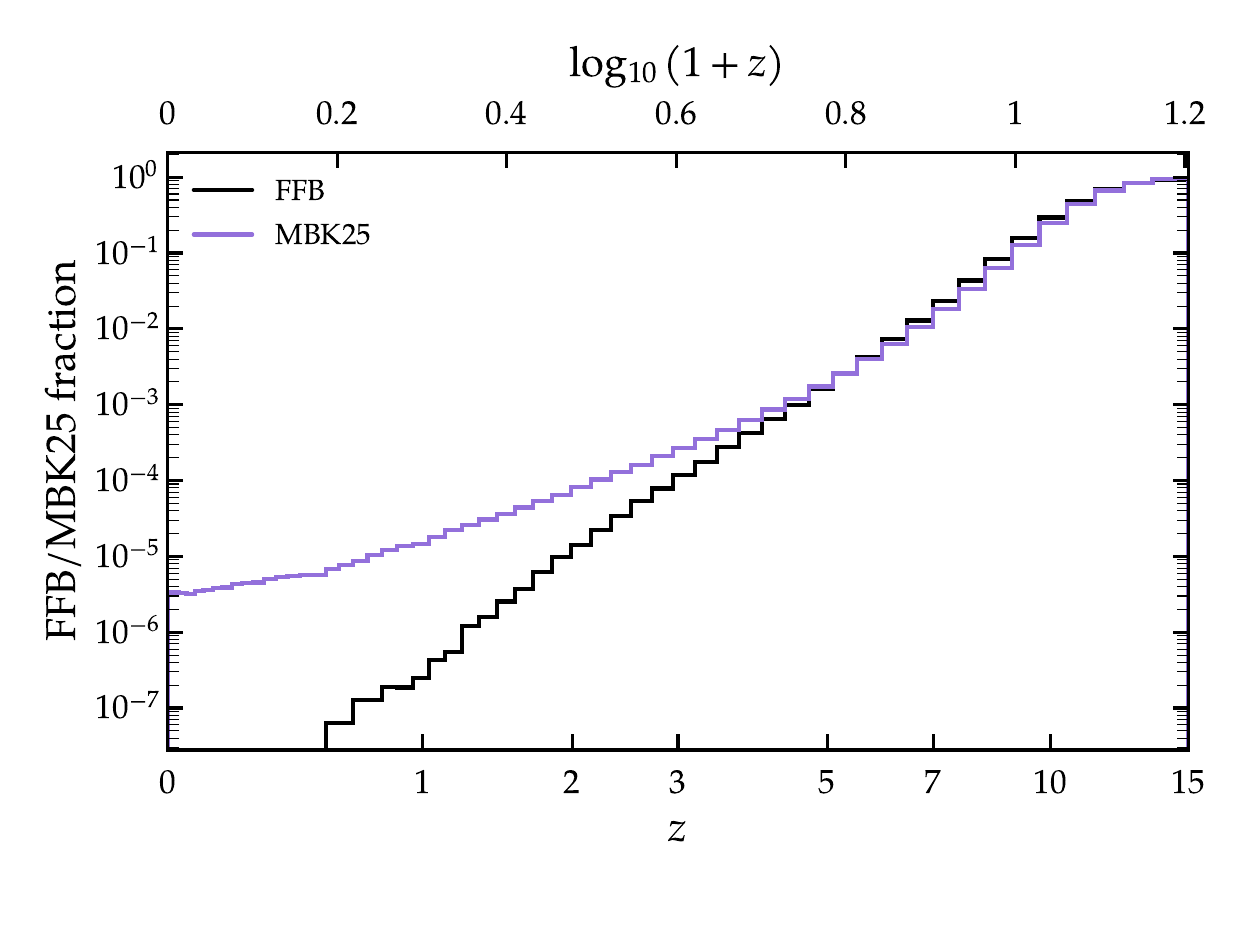}
    \caption{Fraction of galaxies selected by the FFB (black) and MBK25 (purple) criteria as a function of redshift. Both fractions are highest at the earliest snapshots ($93\%-94\%$ at $z\approx14$), where nearly every resolved halo lies above the threshold, and fall steeply toward lower redshift. Below $z\approx4$, both criteria select a small population of group and cluster centrals from the tails of their selection functions.}
    \label{fig:FFB_hist}
\end{figure}
\subsection{Quenching without imposed limits}\label{sec:low_redshifts}

L24 confines FFB galaxies to haloes below a quenching mass of $\rm \sim 10^{12}\ M_{\odot}$, which the threshold reaches at $z\approx5.4$, and D23 conclude that FFBs are less likely at $z<8$, where they are ruled out in disk-dominated galaxies and limited to rare massive haloes in spheroid-dominated galaxies (see D23 for more details). We impose neither limit: the efficient mode acts only on cold gas already in the galaxy, and above $\rm M_{shock}$ the AGN feedback of B26 heats the halo gas and limits further cooling, so SAGE26's own physics decides whether star formation proceeds, morphology, etc.\\
\\
This need not match the FFB picture: \cite{dekel2025b} predict that FFB galaxies quench soon after their starburst, at $z\sim4-7$, with black hole feedback, enhanced by FFB-driven black hole growth, the key to complete quenching. In SAGE26, the efficient mode instead delays AGN quenching in the most massive haloes (\Sec{ffb_properties}): it consumes the cold gas that would otherwise feed the black hole, and SAGE26 does not model FFB-driven black hole seeding or compaction \citep{dekel2025,dekel2026}. Their predicted population of quiescent galaxies at a comoving density of $\rm \sim10^{-5}\ Mpc^{-3}$ offers a direct test, which we leave to future work.\\
\\
At $z\geq6$, omitting these limits matters little, because the threshold mass lies below $\rm 10^{12}\ M_{\odot}$. At lower redshifts, the two thresholds part ways. The slope of the MBK25 threshold in the mass-redshift plane changes with redshift because halo concentrations evolve \citep{boylan-kolchin2025}; in our implementation its slope flattens from $-6.1$ at $\rm 6<z<12$ to $-3.4$ at $z<2$, and it lies below \Eq{eq:ffb_threshold} at $z\leq3$. Both criteria therefore select a sparse tail of group and cluster centrals, as seen in \Fig{fig:FFB_hist}. At $z\approx1$ these make up a fraction $\rm 1.5\times10^{-5}$ of galaxies in the Millennium volume for MBK25 and $\rm 2.5\times10^{-7}$ for FFB, none for FFB below $z\approx0.5$, while MBK25 selects a small fraction of galaxies in the volume, $3.3\times10^{-6}$, at $z=0$. Each episode lasts one or two snapshots, and by $z=0$, $\sim90\%$ of the galaxies selected below $z\approx4$ that survive are quenched. Whether these episodes are physical, or a consequence of applying both criteria well below the redshifts they were built for, remains open.

\subsection{Limitations and future work}\label{sec:future_limitations}

SAGE26 predicts star formation rates but not spectra, and we do not attempt an ultraviolet luminosity function. The conversion would require assumptions about the initial mass function, dust attenuation, and escape fraction that the model does not predict and that dominate at $z>10$.\\
\\
The agreement of SAGE26 with multiple independent observables across a wide redshift range requires further validation to test degeneracies between the model parameters (such as $\rm \alpha_{eff}$, which controls the efficiency of the highly efficient star-forming mode, $\rm \epsilon_{disk}\ and\ \epsilon_{halo}$ which control the supernova feedback reheating and ejection efficiency, and the redshift scaling of the mass loading) and observational systematics. These degeneracies are unlikely to be broken until JWST spectroscopic samples grow.\\
\\
Refining the spatial and physical precision of both the MBK25 and FFB models within SAGE26 will be an upcoming focus of the model's development. In our current MBK25 implementation, we compare the central maximum acceleration $\rm g_{max}$ with the critical threshold $\rm g_{crit}$ and apply enhanced star formation to the entire gas reservoir of the selected halo. In reality, this is an approximation, as gravitational acceleration inherently varies with radius. A more precise treatment would recognise that gravity only overcomes feedback within a critical radius, $\rm r_{crit}$, where the condition $\rm g(r)\geq g_{crit}$ can be satisfied locally. We plan to implement this aspect in the model in the future, where efficient star formation can occur only within an enclosed radius, using a radially resolved disk in SAGE26 following the DarkSAGE model \citep{stevens2024}.\\
\\
Our MBK25 implementation draws each halo's concentration from the median concentration–mass–redshift relation with an assumed log-normal scatter, because the Millennium merger trees provide no fitted scale radius. A self-consistent treatment would instead take each halo's concentration from an NFW fit to its own density profile, so that the scatter, and with it the width of the transition, follows from the simulation rather than being assumed.\\
\\
Because concentration correlates with halo assembly history \citep{wechsler2002}, the MBK25 criterion would then favour early-forming haloes near the threshold, and the two criteria could leave different signatures in how efficient galaxies cluster, an approach already being used to test early galaxy formation scenarios \citep{matteri2026}.\\
\\
Similarly, the FFB model relies on a redshift-dependent threshold mass. D23 derive this theoretical threshold analytically by comparing local star-forming clouds' cooling and free-fall times to a $\rm \sim1\ Myr$ feedback timescale. However, SAGE26 explicitly models gas cooling times natively, although on 10-100 times longer timescales (see B26). This timing detail opens an avenue for future development: deriving the D23 FFB criterion directly within SAGE26.\\
\\
By comparing SAGE26's natively calculated cooling times directly to the $\rm \sim1-3\ Myr$ timescale required for stellar feedback to become effective, the model could dynamically trigger the FFB phase self-consistently without relying on an externally derived mass threshold. We could then directly compare to \cite{somerville2025}, which derives a similar high-redshift efficient star formation calibrated on cloud-scale simulations.\\
\\
The Millennium simulation has coarse snapshot cadences at redshifts $z>10$, which limits the temporal resolution of haloes at early times. Millennium provides 9 snapshots between $z=10-20$ with a median spacing of $\rm 36\ Myr$, and Millennium's particle mass places the $z=10.1$ threshold mass near the resolution limit, so the threshold region is only marginally resolved. On miniUchuu (B26, Figure 12), with $\approx2.4$ times finer mass resolution and a Planck cosmology, the FFB model's stellar mass function above $\rm 10^9\ M_{\odot}$ lies $0.05-0.2$ dex below the Millennium one at $z\approx6-10$, a difference that mixes resolution and cosmology; we have not tested convergence separately, so results in the transition region at $z\geq10$ should be read with this in mind.\\
\\
The natural next step is to apply SAGE26 to higher-resolution simulations such as the Shin Uchuu simulation \citep{ishiyama2021}, which offers a higher particle mass resolution of $\rm 8.97\times 10^{5}\ h^{-1}\ M_{\odot}$ and more snapshots, allowing the investigation of efficient galaxy progenitors and descendants at the dwarf scale and the role of substructure in the inflow regulation that fuels the efficient star-forming activity.

%% file: conclusion.tex
\section{Conclusion}\label{conclusion}
We present the first side-by-side comparison for two models of highly efficient star-forming galaxies at high redshift in the self-consistent cosmological galaxy formation model SAGE26. We implement a halo-mass and redshift criterion following \cite{li2024} that yields feedback-free burst galaxies, and a gravitational-acceleration-based criterion following \cite{boylan-kolchin2025} that yields a highly efficient star-forming galaxy population, and we explore their predictions for the high- and ultra-high-redshift galaxy populations, providing two solutions to the tension between standard galaxy-formation predictions and the abundance of massive, luminous galaxies revealed by JWST at redshifts $z>6$. Our main findings are:
\begin{itemize}
    \item SAGE26 with a low, constant star-formation efficiency underproduces the observed stellar mass function by $\sim 0.5$ dex at $z\approx7$ and by an order of magnitude at $z=10$. Both feedback-free bursts and the \cite{boylan-kolchin2025} implementations resolve this, so SAGE26, as calibrated, requires a high-efficiency phase at these epochs.
    \item At $z\approx10$, where the halo at the threshold is resolved by $\approx30$ particles, efficient galaxies have a median star formation rate $\sim4.5$ times higher than that of the same galaxies without either mode (\Sec{ffb_properties}).
    \item The two criteria share a near-identical threshold and, under a common star formation law, give population statistics that agree to within $\sim0.05$ dex at $z\geq5$ (\Sec{galaxies_methods}); they diverge only below $z\leq3$ (\Sec{sec:low_redshifts}).
    \item The feedback-free burst implementation of \cite{li2024} smooths the transition across the mass threshold with an arbitrary sigmoid. We add a log-normal scatter in halo concentration at fixed mass to the \cite{boylan-kolchin2025} criterion, which used only the median concentration–mass relation. This scatter produces a comparable smooth transition from a physical property of the halo: more concentrated haloes reach the critical acceleration at lower mass. A scatter of $\rm \sigma_{ln\ c} = 0.2$ (\Sec{sec:mbk25_method}), typical of relaxed haloes, gives a width of 0.47 dex, close to the 0.50 dex of the \cite{li2024} sigmoid (\Sec{sec:both_models} and \Sec{sec:spread_in_conc}).
\end{itemize}
Together, these findings show that both the dark matter-enhanced star formation prescription \citep{boylan-kolchin2025} and the feedback-free burst model \citep{li2024} as implemented here, with the efficient mode acting on the whole galaxy cold gas reservoir, can alleviate the high-redshift massive-galaxy tension within a semi-analytic framework.\\
\\
Looking ahead, applying SAGE26 to high-resolution simulations such as Shin Uchuu will enable a more detailed exploration of feedback-free burst or MBK25 galaxy properties and histories to much higher redshifts, while next-generation observations from Euclid and JWST will test how efficiently galaxies formed stars at cosmic dawn. Distinguishing the feedback-free burst and MBK25 scenarios in our models will require halo-specific concentrations or efficient star formation confined to $\rm r_{crit}$, for example through the clustering of efficient galaxies. This work positions SAGE26 as a flexible, computationally efficient environment for interpreting the expanding JWST sample of high- and ultra-high-redshift galaxies and for predicting what remains to be discovered as observations push toward cosmic dawn and to the present day.